\documentclass[pdflatex,sn-mathphys-num]{sn-jnl}
\usepackage{graphicx}%
\usepackage{multirow}%
\usepackage{amsmath,amssymb,amsfonts}%
\usepackage{amsthm}%
\usepackage{mathrsfs}%
\usepackage[title]{appendix}%
\usepackage{xcolor}%
\usepackage{textcomp}%
\usepackage{manyfoot}%
\usepackage{booktabs}%
\usepackage{algorithm}%
\usepackage{algorithmicx}%
\usepackage{listings}%
\usepackage[normalem]{ulem}%
\usepackage{placeins}
\hypersetup{hypertexnames=false}
\theoremstyle{thmstyleone}%
\theoremstyle{thmstyletwo}%

\theoremstyle{thmstylethree}%

\begin{document}
\title{Reply to the Comment on “Observation of Kardar–Parisi–Zhang universal scaling in two dimensions”}

\author[1]{\fnm{Simon} \sur{Widmann}}
\author[1]{\fnm{Simon} \sur{Betzold}}
\author[1]{\fnm{Christian G.} \sur{Mayer}}
\author[1]{\fnm{Johannes} \sur{Düreth}}
\author[1]{\fnm{Siddhartha} \sur{Dam}}
\author[2]{\fnm{Gustav} \sur{John}}
\author[3]{\fnm{Sebastian} \sur{Klembt}}
\author[4]{\fnm{Carl} \sur{Zelle}}
\author[2]{\fnm{Sebastian} \sur{Diehl}}
\author*[1]{\fnm{Sven} \sur{Höfling}}
\email{sven.hoefling@uni-wuerzburg.de}

\affil[1]{\orgname{Julius-Maximilians-Universität Würzburg, Physikalisches Institut and Würzburg-Dresden Cluster of Excellence ctd.qmat}, \orgdiv{Lehrstuhl für Technische Physik}, \city{Würzburg}, \country{Germany}}

\affil[2]{\orgdiv{Institute for Theoretical Physics, University of Cologne}, \city{Cologne}, \country{Germany}}

\affil[3]{\orgdiv{Lehrstuhl für Experimentelle Physik I}, \orgname{Julius-Maximilians-Universität Würzburg}, \city{Würzburg}, \country{Germany}}

\affil[4]{\orgdiv{Department of Physics, Harvard University}, \city{Cambridge, MA}, \country{USA}}

\abstract{
\unboldmath
In a recent comment, \citet{Bloch2026CommentKPZ2D} question our observation of two-dimensional Kardar--Parisi--Zhang (KPZ) scaling in the first-order coherence $|g^{(1)}(\Delta r,\Delta t)|$ of a polariton condensate~\cite{widmann_observation_2026}.
They propose a multiplicative normalization of the measured coherence, $|g^{(1)}_\mathrm{norm}| = \kappa \cdot |g^{(1)}|$, with which they report a scaling collapse for exponential decay in time and Gaussian decay in space.
Upon reconstructing their scaling collapse figures, we find that their conclusion relies on an analysis of the subset of experimental data points that lie within a coherence thresholding band of approximately $0.025<|g^{(1)}|<0.20$, which is not stated in the comment (Appendix~\ref{sec:reply_comment_reconstruction}).
This neglects data points that lie at large times and distances, which do not follow one common curve in exponential-time/Gaussian-space coordinates.
An analysis of the full measured data set without multiplicative normalization ($\kappa=1$) shows that our original conclusion of 2D KPZ scaling holds, apart from short length and time scales, and the exponential-time/Gaussian-space scaling proposed by \citet{Bloch2026CommentKPZ2D} results from their selection of the experimental data, in combination with a fitted normalization $\kappa$.
With $\kappa$ fitted to the coherence data, different scaling laws with a similar ratio $\beta/\chi$ can be matched within a sufficiently narrow coherence thresholding band.
Remarkably, even an ideal synthetic data set generated directly from the KPZ scaling function exhibits an apparent exponential-time/Gaussian-space collapse when subjected to the same coherence thresholding band and a fitted multiplicative normalization.
This demonstrates that a collapse restricted to the coherence thresholding band of the comment and obtained with a fitted $\kappa$ is not sufficient to discriminate between the two scaling scenarios.
Our analysis therefore reaffirms the experimental evidence for two-dimensional KPZ scaling at low excitation power.
Deviations from KPZ scaling at higher excitation power were already reported in our original work \cite{widmann_observation_2026}.
}

\maketitle

\section{Summary of our response}

The central question addressed in this reply is whether the experimental observations at low excitation power support the identification of two-dimensional Kardar--Parisi--Zhang (KPZ) universality.
The evolution of the scaling behaviour at higher excitation powers constitutes a distinct physical question, as mentioned in our original work~\cite{widmann_observation_2026}.
For the square lattice, the observation of KPZ scaling is at $p_\mathrm{r}=P/P_\mathrm{th}=1.061$ in the main data set of our original work~\cite{widmann_observation_2026}, where $P$ is the excitation power and $P_\mathrm{th}$ the condensation threshold power.
At higher powers, a departure from the 2D KPZ regime is already documented in our Supplementary Material~\cite[Supplementary Material]{widmann_observation_2026} for the square lattice.

\begin{figure}[!t]
\centering
\includegraphics[width=\textwidth]{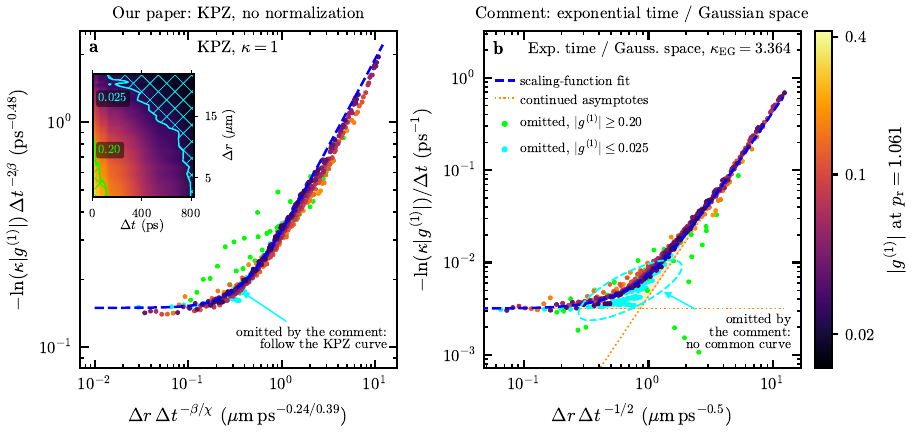}
\caption{\textbf{Normalization-dependent square-lattice scaling collapses at $p_\mathrm{r}=1.061$}.
Panel \textbf{a} uses 2D KPZ exponents $\beta=0.24$, $\chi=0.39$ and the unnormalized data ($\kappa=1$), as in our original work.
Panel \textbf{b} uses exponential-time/Gaussian-space (EG) exponents $\beta=0.5$, $\chi=1$ and the joint cut-fit normalization $\kappa_\mathrm{EG}=3.364$ (Appendix~\ref{sec:reply_cut_fits}), as proposed in the comment.
KPZ with $\kappa_\mathrm{KPZ}=1.916$ and EG scaling with $\kappa=1$ are shown in Fig.\,\ref{fig:reply_collapses_appendix}.
The inset in panel \textbf{a} shows raw $|g^{(1)}|$.
Green and cyan points are above and below the coherence thresholding band $0.025<|g^{(1)}|<0.20$ used in Fig.\,8 of \citet{Bloch2026CommentKPZ2D}, respectively.
These data are omitted in the comment.
In \textbf{b}, the dashed ellipse marks the cloud of omitted points with $|g^{(1)}|\leq0.025$.
In \textbf{a}, the omitted low-coherence points (cyan) follow the KPZ scaling function, whereas in \textbf{b} they spread between the EG scaling function and its continued asymptotes instead of following one common curve.
The contour lines in the inset mark the thresholds $|g^{(1)}_\mathrm{min}|=0.025$ and $|g^{(1)}_\mathrm{max}|=0.20$.
In \textbf{b}, orange lines show the temporal and spatial asymptote of the fitted EG scaling function, with orange shading between the asymptotes and the scaling function (Eq.~\eqref{eq:reply_st_collapse}).
Section~\ref{sec:reply_omitted_points} compares the effect of restoring these points in the two representations.
}
\label{fig:reply_low_power_collapses}
\end{figure}

We do not regard the necessity or physical justification of an additional multiplicative normalization $\kappa$ as established, as used by \citet{Fontaine}.
Allowing it nevertheless, we examine whether the data distinguish the proposed scaling laws.
First, \citet{Bloch2026CommentKPZ2D} state that their analysis employs \textquotedblleft the same fixed space-time windows as in the previous section\textquotedblright\ and includes \textquotedblleft all the data points available\textquotedblright, yielding an exponential-time/Gaussian-space (EG) collapse \textquotedblleft without the need to discard data points\textquotedblright.
However, our attempts to reproduce the published collapses suggest that the underlying data selection is inconsistent with the stated space-time windows and instead involves an additional coherence thresholding criterion that is not specified in the comment.
We reproduce the point selection in Fig.~8 of the Bloch et al.\ comment by restricting the full map to the coherence thresholding band of approximately $0.025<|g^{(1)}|<0.20$ (Appendix~\ref{sec:reply_comment_reconstruction}).
Restoring the omitted points and analyzing all measured data reveals a spread rather than collapse onto a common curve in EG coordinates, predominantly at large $\Delta r$ and $\Delta t$, where the finite-size effects, as proposed by the comment, should be strongest (Fig.~\ref{fig:reply_low_power_collapses}).
Second, we show how an ideal synthetic 2D KPZ map, generated from the KPZ scaling function (approximated as in Appendix~\ref{sec:reply_finite_distance}) with the nonuniversal parameters of our KPZ fit to the measured data, yields an apparent EG scaling collapse under the same coherence thresholding band with the normalization $\kappa_\mathrm{EG}=3.364$ from our joint fit of the temporal and spatial cuts, as the comment gives no numerical value (Fig.~\ref{fig:reply_synthetic_kpz_to_st} and Appendix~\ref{sec:reply_cut_fits}).
Agreement within this coherence thresholding band, after fitting the normalization, is therefore insufficient to distinguish KPZ from EG scaling.
With $\kappa$ fitted to the coherence data, different scaling laws with a similar ratio $\beta/\chi$ can be matched within a sufficiently narrow coherence thresholding band, even for a perfect KPZ map.
Therefore, the collapse obtained from the data selected by \citet{Bloch2026CommentKPZ2D} does not show that our observation of KPZ scaling at low excitation power results from omitting a normalization correction.
Using all measured points without a $\kappa$-normalization, the coherence map at $p_\mathrm{r}=1.061$ follows the 2D KPZ scaling function, apart from short length and time scales (Fig.~\ref{fig:reply_low_power_collapses}\textbf{a}), which supports our observation of KPZ scaling.
\section{Normalization, scaling exponents and model definitions}
\label{sec:reply_normalization}
Here, we recall the multiplicative normalization $\kappa$ proposed by \citet{Bloch2026CommentKPZ2D} and show how it enters and modifies the scaling collapse.
Here $|g^{(1)}|$ is the measured coherence magnitude.
Throughout, $\kappa$ denotes this normalization,
\begin{equation}
|g^{(1)}_\mathrm{norm}(\Delta r,\Delta t)|=\kappa\,|g^{(1)}(\Delta r,\Delta t)|.
\label{eq:reply_normalization}
\end{equation}
Setting $\kappa=1$ leaves the measured coherence unchanged.
We denote the value fitted for the KPZ model by $\kappa_\mathrm{KPZ}$ and the value fitted for the EG model by $\kappa_\mathrm{EG}$.
Using the scaling exponents $\beta$ and $\chi$, the scaling collapse coordinates of the normalized coherence are given by
\begin{equation}
X=\Delta r\,\Delta t^{-\beta/\chi},\qquad
Y=-\ln\!\left(\kappa|g^{(1)}(\Delta r,\Delta t)|\right)\Delta t^{-2\beta}.
\label{eq:reply_collapse}
\end{equation}
Data following the assumed scaling law should fall on a common curve in these coordinates.
Changing $\kappa$ modifies the scaling collapse
\begin{equation}
Y=-\ln|g^{(1)}(\Delta r,\Delta t)|\,\Delta t^{-2\beta}-\ln\kappa\,\Delta t^{-2\beta},
\label{eq:reply_kappa_shift}
\end{equation}
shifting it by $-\ln\kappa\,\Delta t^{-2\beta}$, which only vanishes for $\kappa=1$.
As the collapse is displayed in log-log coordinates, points with $\Delta t=0$ or $\kappa|g^{(1)}|\geq1$ cannot be shown.
Since the shift depends on $\Delta t$, a fitted $\kappa$ changes the shape of the collapse and can by itself improve or spoil its apparent quality.
In fits of the temporal and spatial cuts, a fitted $\kappa$ covaries strongly with the scaling exponents.
Equivalently, within a sufficiently narrow coherence thresholding band, a fitted normalization can make data following one scaling law appear to collapse in the coordinates of another law with a similar ratio $\beta/\chi$.

\subsection{The two-dimensional KPZ and exponential-time/Gaussian-space models}
We compare two scaling models: 2D KPZ scaling, as in our original work, and the EG decay proposed by \citet{Bloch2026CommentKPZ2D}.
Each of the models predicts that all points within its scaling regime fall on one common curve in the respective collapse coordinates.
For two-dimensional KPZ scaling, the scaling exponents are numerically determined in literature as $\beta=0.24$ and $\chi=0.39$.
The full spatiotemporal scaling is given by the numerically determined universal scaling function, and its approximation in Appendix~\ref{sec:reply_finite_distance}.

The comment generalizes the spatiotemporal EG scaling for finite $\Delta r$ and $\Delta t$, in Eq.\,(9) of the comment, assuming it to be separable
\begin{equation}
|g^{(1)}_\mathrm{EG}(\Delta r,\Delta t)|=\frac{1}{\kappa}\exp\!\left[-\frac12(a_t\Delta t+a_r\Delta r^2)\right].
\label{eq:reply_st_model}
\end{equation}
Here $a_t$ and $a_r$ are temporal and spatial decay coefficients.
The combined model has $\beta=1/2$ and $\chi=1$, giving
\begin{equation}
X=\frac{\Delta r}{\sqrt{\Delta t}},\qquad
Y=\frac{-\ln(\kappa|g^{(1)}|)}{\Delta t}
=\frac12(a_t+a_rX^2).
\label{eq:reply_st_collapse}
\end{equation}
Note that the assumed separability specifies the crossover between the two asymptotes of the scaling function, including the curvature in the crossover region.
Independent of separability, the presence of any particular scaling requires the rescaled points to follow one common curve.

\section{Comparison of scaling models at low excitation power}
Here, we show that the EG collapse of the comment at $p_\mathrm{r}=1.061$ only includes points within a coherence thresholding band, which the comment does not state explicitly.
We reconstruct this band from the figures of the comment (Fig.~\ref{fig:reply_comment_reconstruction} in Appendix~\ref{sec:reply_comment_reconstruction}).
Restoring the omitted points, the data no longer follow a common curve in the EG coordinates of the comment, particularly at large $\Delta r$ and $\Delta t$.
In contrast, the same points at large $\Delta r$ and $\Delta t$ follow the KPZ scaling collapse of our original work.
We use the square-lattice coherence map at $p_\mathrm r=1.061$, the main data set of our original work.

\subsection{The collapse and the points excluded by coherence thresholding}
\label{sec:reply_omitted_points}
Figure~\ref{fig:reply_low_power_collapses} compares the same measured map in KPZ and EG scaling collapse coordinates.
Panel \textbf{a} shows the unnormalized KPZ collapse of our original work, and panel \textbf{b} the EG collapse with the joint cut-fit normalization $\kappa_\mathrm{EG}=3.364$ (Appendix~\ref{sec:reply_cut_fits}).
Figure~\ref{fig:reply_collapses_appendix} shows the two other combinations, KPZ with its joint cut-fit normalization $\kappa_\mathrm{KPZ}=1.916$ and EG scaling without normalization ($\kappa=1$).
Without normalization, the EG coordinates do not collapse the data (Fig.\,\ref{fig:reply_collapses_appendix}\textbf{b}), whereas the KPZ collapse requires no normalization (Fig.\,\ref{fig:reply_low_power_collapses}\textbf{a}).
For each model, we determine one shared multiplicative normalization $\kappa$ by fitting the temporal and spatial cuts jointly (Appendix~\ref{sec:reply_cut_fits}).

In our original work~\cite{widmann_observation_2026}, a $3\sigma$ hypothesis test excluded points from the collapse in Fig.\,\ref{fig:reply_low_power_collapses}\textbf{a}, all of them at short length and time scales, where universal scaling is not expected~\cite{Bloch2026CommentKPZ2D,widmann_observation_2026}.
Figures~3A and B of that work show these points as grey crosses.
In the present reply, we also display these points, which deviate from the common curve mainly at small $\Delta r$ and $\Delta t$.
In Fig.\,\ref{fig:reply_low_power_collapses}\textbf{a} and \textbf{b}, we fit the two nonuniversal scale parameters of each scaling function to all displayed points, including those outside the comment's coherence thresholding band, accounting for the measurement uncertainties and uneven sampling of the coherence map (Appendix~\ref{sec:reply_experimental_fit}).

The comment states to \textquotedblleft use all the data points available\textquotedblright\ within fixed space-time windows.
However, the collapses in Fig.\,8 of the comment only show points within an additional coherence thresholding band, which is neither stated nor described in the comment.
We reconstruct this band from Fig.\,8 of the comment as approximately $0.025<|g^{(1)}|<0.20$ (Appendix~\ref{sec:reply_comment_reconstruction}).
The power-series collapses in Figs.\,4, 5, 10 and 11 of the comment apply similar thresholding in the coherence.
In Figs.\,4 and 5 of the comment, the colour scale spans our whole measured $|g^{(1)}|$ range, while only a subset of points is actually displayed in the collapse, despite the captions labelling them as a \textquotedblleft data collapse of the full space-time map\textquotedblright.
In Fig.\,\ref{fig:reply_low_power_collapses}, we display the points outside the coherence thresholding band of Fig.\,8 of the comment as green ($|g^{(1)}|\geq0.20$) and cyan ($|g^{(1)}|\leq0.025$) markers.
The high coherence points omitted by the comment lie at small $\Delta r$ and $\Delta t$, where transients need not follow universal scaling, as noted in the comment.

The omitted low-$|g^{(1)}|$ points are concentrated at large $\Delta r$ and $\Delta t$, where the finite-size effects proposed by \citet{Bloch2026CommentKPZ2D} should apply.
While both our original analysis and the comment exclude points at short scales, where universal scaling is not expected, the comment additionally removes the points at large scales.
In Fig.\,\ref{fig:reply_low_power_collapses}\textbf{a}, these large-scale points lie on the KPZ scaling function and are therefore largely covered by the points inside the coherence thresholding band, as expected for a successful collapse.
In Fig.\,\ref{fig:reply_low_power_collapses}\textbf{b}, these points mostly fill the region between the EG scaling function and its continued asymptotes instead of following one common curve.
Reproducing the corresponding panel in Fig.\,4 of the comment from the released data requires $\kappa_\mathrm{EG}\simeq3.76$ (Appendix~\ref{sec:reply_comment_reconstruction}).
This value is close to the result of the comment's procedure, a straight-line fit to only the temporal cut within the window shaded in Fig.\,1 of the comment, extrapolated to $\Delta t=0$, whereas our joint fit of both cuts gives $\kappa_\mathrm{EG}=3.364$.
The same straight-line fit to the temporal cut of the perfect synthetic KPZ map with $\kappa=1$ at $\Delta r_\mathrm{min}\simeq1.87\,\mathrm{\mu m}$, as in the comment, (Section~\ref{sec:reply_synthetic}) gives $\kappa_\mathrm{EG}\simeq3.7$, so this value already arises from fitting an exponential decay to the KPZ crossover, without any normalization of the data.

\subsection{Implications for the proposed finite-size regime}
The comment reports a Gaussian spatial decay and expects finite-size effects at large $\Delta r$, where the boundaries \textquotedblleft prevent fluctuations from ever-growing\textquotedblright.
A finite-size effect that limits the phase fluctuations at the system boundaries would precisely imply a decay of $\ln|g^{(1)}|$ with a smaller power of $\Delta r$ than in the KPZ regime $\propto\Delta r^{2\chi}$, with $2\chi\simeq0.78<2$.
The opposite is true for a Gaussian decay of $|g^{(1)}|$, where $-\ln|g^{(1)}|\propto\Delta r^2$.
The proposed finite-size mechanism is therefore difficult to reconcile with the Gaussian spatial regime.
The comment fits the temporal and spatial cuts, $|g^{(1)}(\Delta r_\mathrm{min},\Delta t)|$ and $|g^{(1)}(\Delta r,0)|$, within fixed windows, which probe the asymptotes of the scaling function.
These asymptotes can additionally be affected by nonuniversal short-scale physics and by the finite system size.
In contrast, the full space--time map also includes the crossover between the asymptotes, which allows for a clearer distinction between the possible regimes, such as KPZ and finite-size-dominated decay (Fig.~\ref{fig:reply_low_power_collapses}).

\begin{figure}[!t]
\centering
\includegraphics[width=\textwidth]{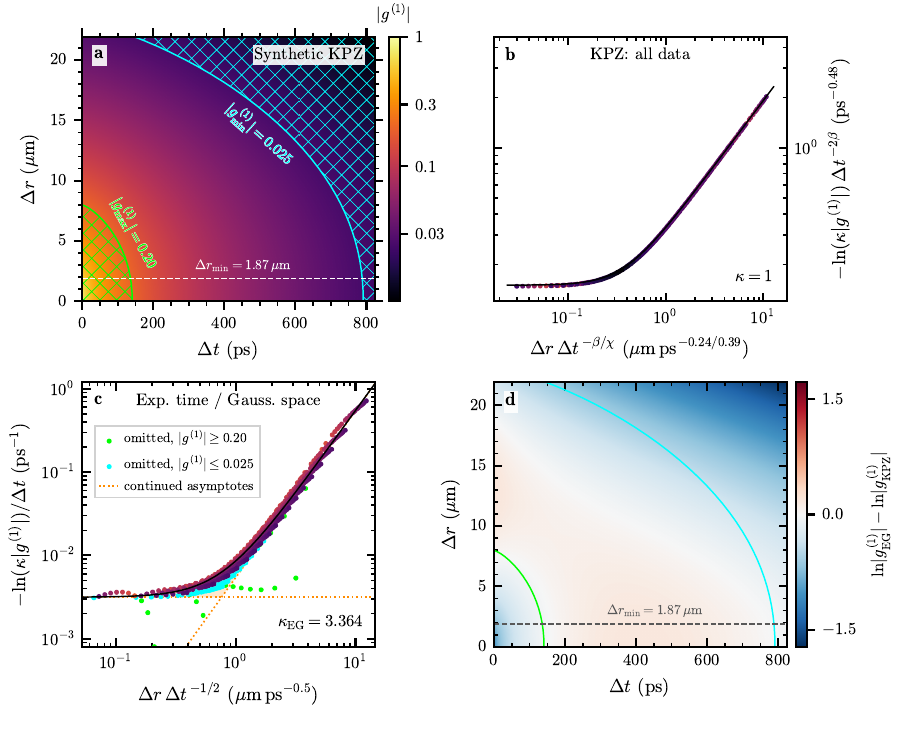}
\caption{\textbf{Apparent EG collapse of a perfect synthetic KPZ map. a}, Synthetic KPZ coherence map, equation\,(\ref{eq:reply_synthetic_map}), with $\kappa=1$, $C_t=0.2997985\,\mathrm{ps}^{-0.48}$ and $C_r=0.6371045\,\mathrm{\mu m}^{-0.78}$.
The map extends beyond the smallest measured $\Delta r_\mathrm{min}\simeq1.87\,\mathrm{\mu m}$ to $\Delta r=0$, where $|g^{(1)}(0,0)|=1$.
The hatching marks data outside the coherence thresholding band $0.025<|g^{(1)}|<0.20$ used by the comment for the $p_r\approx1.061$ EG scaling collapse (Appendix \ref{sec:reply_comment_reconstruction}).
\textbf{b}, KPZ scaling collapse of the map from \textbf{a} with $\Delta t>0$, with the approximated 2D KPZ scaling function (black) the map is generated from.
\textbf{c}, Collapse in EG coordinates with the normalization $\kappa_\mathrm{EG}=3.364$ from our experimental joint cut fit (Fig.\,\ref{fig:reply_low_power_collapses}\textbf{b}).
Green and cyan circles mark points outside of the coherence thresholding band, as in Fig.\,\ref{fig:reply_low_power_collapses}.
The black curve shows the EG scaling function fit (Equation \eqref{eq:reply_st_collapse}) to the synthetic points inside the reconstructed coherence thresholding band.
Orange dotted lines show its continued temporal and spatial asymptotes.
\textbf{d}, Residuals $\ln|g^{(1)}_\mathrm{EG}|-\ln|g^{(1)}_\mathrm{KPZ}|$ following from the fitted EG model and the underlying map, evaluated over the $\Delta r$-$\Delta t$-map presented in \textbf{a}.
Details of the synthetic maps and collapses are given in Section~\ref{sec:reply_synthetic}.
}
\label{fig:reply_synthetic_kpz_to_st}
\end{figure}
\section{Apparent exponential-time/Gaussian-space scaling collapse of a synthetic KPZ map}
\label{sec:reply_synthetic}
To identify a universality class from a scaling collapse, the analysis should be able to distinguish between competing scaling scenarios.
A particularly direct test of this discriminatory power is to apply the proposed analysis to a data set for which the underlying scaling law is known exactly.
Here, we show that starting from a perfect synthetic 2D KPZ coherence map, coherence thresholding combined with the normalization $\kappa$ yields an apparent EG collapse.
An EG collapse within the coherence thresholding band of the comment is therefore no evidence against KPZ scaling.
Using all points of the measured map and $\kappa=1$, our data follow the KPZ scaling function, except at short length and time scales (Fig.\,\ref{fig:reply_low_power_collapses}\textbf{a}).
A synthetically generated KPZ map allows us to test the effects of normalization combined with coherence thresholding when the underlying scaling law is known.
We generate a two-dimensional KPZ coherence map with $\kappa=1$, using the approximation in equation\,(\ref{eq:F_interpolation}),
\begin{equation}
|g^{(1)}_\mathrm{syn}(\Delta r,\Delta t)|=\exp\!\left\{-\tfrac12\left[(C_t\Delta t^{2\beta})^\alpha+(C_r\Delta r^{2\chi})^\alpha\right]^{1/\alpha}\right\},
\label{eq:reply_synthetic_map}
\end{equation}
with $\beta=0.24$, $\chi=0.39$ and $\alpha\simeq2.753$, fitted to the numerical scaling function (Appendix~\ref{sec:reply_finite_distance}). The nonuniversal parameters $C_t$ and $C_r$ are taken from the $\kappa=1$ KPZ scaling-function fit to the measured data in Fig.\,\ref{fig:reply_low_power_collapses}\textbf{a}, such that the synthetic map has the same time and length scales as the experiment.
While the maps in Fig.\,\ref{fig:reply_synthetic_kpz_to_st}\textbf{a} and \textbf{d} are displayed on a dense grid, both collapses in Fig.\,\ref{fig:reply_synthetic_kpz_to_st}\textbf{b} and \textbf{c} use the same $\Delta r$ and $\Delta t$ axis as in the measurement.
Using all points, the KPZ collapse is recovered (Fig.\,\ref{fig:reply_synthetic_kpz_to_st}\textbf{b}).
However, applying the coherence thresholding band of the comment and the multiplicative normalization $\kappa_\mathrm{EG}=3.364$ from our experimental joint cut fit (Fig.\,\ref{fig:reply_low_power_collapses}\textbf{b}
and Appendix \ref{sec:reply_cut_fits}) yields an apparent EG collapse (Fig.\,\ref{fig:reply_synthetic_kpz_to_st}\textbf{c}), despite starting from a synthetic KPZ map. 
The nonuniversal parameters $a_t$ and $a_r$ of the EG scaling function in Fig.\,\ref{fig:reply_synthetic_kpz_to_st}\textbf{c} are fitted to the synthetic data within the coherence thresholding band (Appendix~\ref{sec:reply_weights}).
Restoring the points outside the coherence thresholding band makes departures from the apparent collapse more pronounced, and the residual map in Fig.\,\ref{fig:reply_synthetic_kpz_to_st}\textbf{d} shows the mismatch with the fitted model over the full map.
Remarkably, the cyan data points at $|g^{(1)}|<|g^{(1)}_\mathrm{min}|$ show the same structure as the experimental data in Fig.\,\ref{fig:reply_low_power_collapses}\textbf{b}, filling the region between the scaling function proposed by \citet{Bloch2026CommentKPZ2D} and its continued asymptotes, but failing to collapse onto a common curve outside the coherence thresholding band.

\section{Conclusion}
The comment by \citet{Bloch2026CommentKPZ2D} proposes introducing an additional normalization factor $\kappa$ into the analysis of our data, but its necessity remains to be established.
Even when allowing for such a normalization, reinstating the data points excluded by the inferred coherence thresholding band (Appendix~\ref{sec:reply_comment_reconstruction}) reveals that the low-power data fail to collapse onto a common curve in EG coordinates at long delays and large spatial separations, precisely where the proposed finite-size regime is expected to emerge.
Applying the same coherence thresholding band to a synthetic KPZ coherence map yields an apparent EG collapse, although the map follows KPZ scaling by construction.
Therefore, agreement within the coherence thresholding band applied by \citet{Bloch2026CommentKPZ2D} cannot uniquely identify the proposed scaling law.
The triangular-lattice collapse in Fig.\,9 of the comment is restricted to a similar coherence thresholding band.
The analysis in this reply is carried out for the square lattice.
More generally, with $\kappa$ adjustable, different critical exponents $\beta$ and $\chi$ can be matched within a narrow coherence thresholding band, thus yielding a spurious universal scaling collapse.
When all measured data points are included without additional normalization ($\kappa=1$), the coherence map at $p_\mathrm{r}=1.061$ follows the 2D KPZ scaling function, with deviations confined to short length and time scales (Fig.\,\ref{fig:reply_low_power_collapses}\textbf{a}).
Our analysis thus reaffirms the experimental evidence for two-dimensional KPZ scaling in the square lattice at low excitation power.
Departures from KPZ scaling at higher excitation powers were previously reported in our original work~\cite{widmann_observation_2026}.

\clearpage
\begin{appendices}
\makeatletter\@addtoreset{figure}{section}\makeatother
\section{Asymptote fitting at finite $\Delta r$}
\label{sec:reply_finite_distance}
In the square-lattice data set, the spatial autocorrelation point lies between four lattice sites.
The temporal cut at $\Delta r=0$ is therefore not measured.
The smallest available spatial offset is $\Delta r_\mathrm{min}\simeq1.87\,\mathrm{\mu m}$.
At finite $\Delta r$, as in $|g^{(1)}(\Delta r_\mathrm{min},\Delta t)|$, the temporal cut depends on the full 2D KPZ scaling function.
No exact analytical expression for this function is known.
In particular, $-\ln|g^{(1)}(\Delta r_\mathrm{min},\Delta t)|$ is not linear in $\Delta t^{2\beta}$ at small $\Delta t$.
If the proposed normalization is admitted, 2D KPZ scaling is characterized by
\begin{equation}
-\ln\left|g^{(1)}_{\mathrm{norm}}(\Delta r,\Delta t)\right|= \frac{1}{2} \left(\frac{\Delta t}{\tau}\right)^{2\beta} F\!\left(\frac{\Delta r}{\ell}\left(\frac{\Delta t}{\tau}\right)^{-\beta/\chi}\right), 
\label{eq:kpz_universal_scaling}
\end{equation}
where $|g^{(1)}_\mathrm{norm}|=\kappa\,|g^{(1)}|$ is the normalized coherence, $\tau$ and $\ell$ are non-universal time and length scales and $F(\xi)$ is the universal scaling function with the argument $\xi=(\Delta r/\ell)(\Delta t/\tau)^{-\beta/\chi}$.
Here, $F$ is normalized to $F(0)=1$.
For the collapse, we use 
\begin{equation}
Y\equiv-\ln|g^{(1)}_\mathrm{norm}(\Delta r,\Delta t)|\,\Delta t^{-2\beta}
=\frac{1}{2}\tau^{-2\beta}F\!\left(\frac{\Delta r}{\ell}\left(\frac{\Delta t}{\tau}\right)^{-\beta/\chi}\right).
\label{eq:log_convention_conversion}
\end{equation}
To express the collapse in the coordinates of $F$, we use $\xi=\tau^{\beta/\chi}X/\ell$ and $F(\xi)=2\tau^{2\beta}Y$ for readability.
At $\Delta r=0$, $F(0)=1$ gives $|g^{(1)}_\mathrm{norm}(0,\Delta t)|=\exp[-\tfrac12(\Delta t/\tau)^{2\beta}]$.

\begin{figure}[!htbp]
  \centering
  \includegraphics[width=0.59\textwidth]{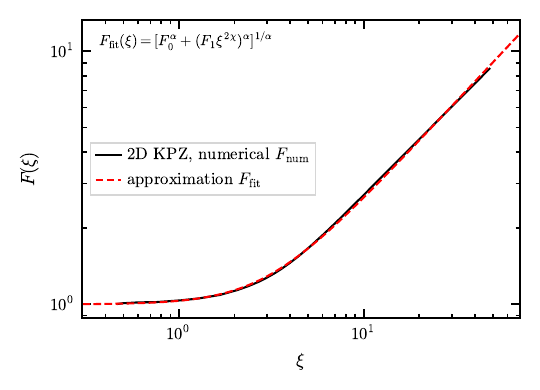}
  \caption{\textbf{Fit of the 2D KPZ universal scaling function.}
Black: numerically computed stationary 2D KPZ scaling function $F_\mathrm{num}(\xi)$~\cite{widmann_observation_2026}.
Red dashed: the approximation $F_\mathrm{fit}(\xi) = \left[F_0^{\alpha} + \left(F_1\, \xi^{2\chi}\right)^{\alpha}\right]^{1/\alpha}$, obtained by a least-squares fit of $\ln F_\mathrm{fit}$ to $\ln F_\mathrm{num}$.
The fitted crossover parameter is $\alpha \simeq 2.753$, whereas $F_0$ and $F_1$ depend on the normalization of $F$.
}
\label{fig:kpz_scaling_function_fit}
\end{figure}
\FloatBarrier

Whereas \citet{Bloch2026CommentKPZ2D} fit a straight line to this cut, fitting Eq.~\eqref{eq:kpz_universal_scaling} at $\Delta r=\Delta r_\mathrm{min}$ accounts for the finite-distance crossover when determining $\kappa$.
Although no analytical solution for $F(\xi)$ is known, we approximate it by our own empirical interpolation
\begin{equation}
F_\mathrm{fit}(\xi) = \left[F_0^{\alpha} + \left(F_1\, \xi^{2\chi}\right)^{\alpha}\right]^{1/\alpha},
\label{eq:F_interpolation}
\end{equation}
which follows the known asymptotic behaviour and approximates the curvature of the crossover at finite length scales with $\alpha\simeq2.753$, fitted to the numerically computed scaling function.
The fit to the numerically simulated scaling function is shown in Fig.\,\ref{fig:kpz_scaling_function_fit}.
Its deviations from the numerical scaling function are small compared with the experimental uncertainties in this work.
Approximating $F$ by $F_\mathrm{fit}$ and solving for $|g^{(1)}|$ gives
\begin{equation}
\ln \left|g^{(1)}(\Delta r_\mathrm{min},\Delta t)\right|\simeq -\ln\kappa -\tfrac{1}{2}\left[\left(A\,\Delta t^{2\beta}\right)^{\alpha}+ B^{\alpha}\right]^{1/\alpha},
\label{eq:finite_distance_cut}
\end{equation}
with $A=F_0\,\tau^{-2\beta}$ and $B=F_1\,(\Delta r_\mathrm{min}/\ell)^{2\chi}$.
Without using this fit function, an intercept of the measured finite-distance cut can arise even for $\kappa=1$, and does not by itself establish a normalization offset.

\section{Fit windows and finite-distance geometry}
\label{sec:reply_cut_fits}
\begin{figure}[!t]
  \centering
  \includegraphics[width=\textwidth]{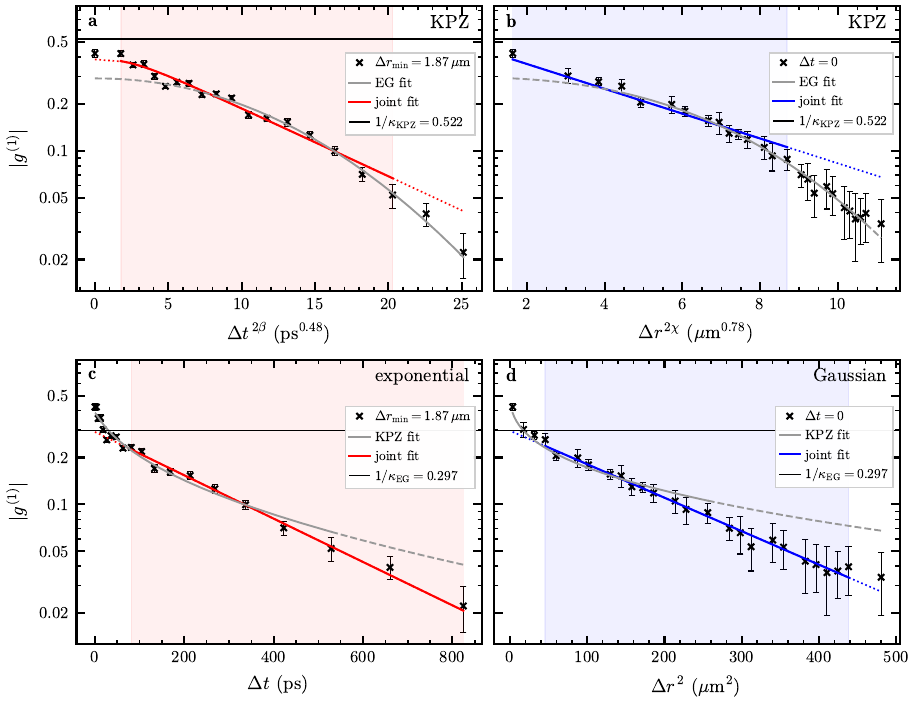}
  \caption{\textbf{Joint temporal and spatial cut fits at low excitation power.}
Square-lattice coherence data at $p_\mathrm{r}=P/P_\mathrm{th}=1.061$.
Panels \textbf{a},\textbf{c} show the temporal cut at the smallest available separation $\Delta r_\mathrm{min}\simeq1.87\,\mathrm{\mu m}$; panels \textbf{b},\textbf{d} show the spatial cut at $\Delta t=0$.
The temporal fit in panel \textbf{a} uses Eq.~\eqref{eq:finite_distance_cut}, with $\beta=0.24$, $\chi=0.39$ and fixed crossover parameter $\alpha\simeq2.753$.
The spatial fit in panel \textbf{b} uses the zero-delay limit, $\ln|g^{(1)}(\Delta r,0)|=-\ln\kappa-\tfrac12 c_r\Delta r^{2\chi}$, with $c_r=F_1\ell^{-2\chi}$.
Panels \textbf{c} and \textbf{d} use $|g^{(1)}|=\kappa^{-1}\exp[-(a_t|\Delta t|+a_r\Delta r^2)/2]$.
Each model provisionally allows a normalization $\kappa$ shared between its two cuts, defined by $|g^{(1)}_\mathrm{norm}|=\kappa|g^{(1)}|$, and is fitted using least squares.
The intervals used for fitting are highlighted with colored shading.
The fitting intervals differ between models.
With a fitted $\kappa$, each model follows the cuts within a different range.
While the EG fit is closer to the data at large $\Delta t$ and $\Delta r$ (\textbf{c},\textbf{d}), the KPZ fit in \textbf{a} is much closer at short $\Delta t$, where the relative uncertainties are small.
The black horizontal lines indicate $1/\kappa$.
Grey curves show the competing model with its own joint-fit parameters: EG in panels \textbf{a},\textbf{b} and KPZ in panels \textbf{c},\textbf{d}. They are solid within that model's fit interval and dashed outside it.}
\label{fig:reply_asymptote_fits}
\end{figure}
For fits that provisionally allow a normalization correction $\kappa$, we use the finite-$\Delta r$ expression derived in Appendix~\ref{sec:reply_finite_distance}.
With the exponents fixed for each model, the cut fits determine the amplitudes and one shared normalization.
Each joint fit has three free parameters: two coefficients ($c_t,c_r$ for KPZ or $a_t,a_r$ for EG decay) and one shared, provisionally allowed $\kappa$.
The spatial coefficient $c_r$ enters both KPZ cuts because the temporal cut is measured at finite separation.
In Eq.~\eqref{eq:finite_distance_cut}, this gives $A=c_t$ and $B=c_r\Delta r_\mathrm{min}^{2\chi}$.
To estimate the uncertainty in the multiplicative normalization $\kappa$ while allowing for uncertainty in the KPZ exponents, one would fit $\kappa$, $\beta$ and $\chi$ jointly with the amplitudes.
The strong covariance between $\kappa$ and the exponents can substantially increase the uncertainty in $\kappa$.

Figure~\ref{fig:reply_asymptote_fits}\textbf{a} and \textbf{b} show the KPZ fits, panels \textbf{c} and \textbf{d} show the EG fits.
The shaded regions mark the fit windows, which we chose manually.
The fitted normalization depends on the choice of these windows.
The point shared by both cuts at $\Delta t=0$ is included only in the spatial fit, so it is not counted twice in the joint fit of $\kappa$.
The KPZ fit follows the temporal crossover but deviates from the spatial data at the largest separations.
The curves continued beyond the fit windows show where agreement with each model breaks down.
While the EG fit is closer to the data at large $\Delta t$ and $\Delta r$, where the relative uncertainties are large, the KPZ fit is closer at short $\Delta t$, where they are small.
There, the deviation of the KPZ fit relative to the measurement uncertainty is much smaller than that of the EG fit (Fig.~\ref{fig:reply_asymptote_fits}\textbf{a}).
Because the models use different fit windows, comparing their residuals would compare different data points.
We therefore assess the resulting collapses over the full measured map.

\FloatBarrier
The cut fits constrain $\kappa$ from two one-dimensional sections of the 2D coherence map.
They do not determine the full scaling function, which also describes the crossover between the asymptotes.
In contrast, the scaling collapses test the full spatiotemporal scaling, including the points outside the cut windows.
Our joint fit gives $\kappa_\mathrm{EG}=3.364$ for the EG model.

\begin{figure}[!htbp]
\centering
\includegraphics[width=\textwidth]{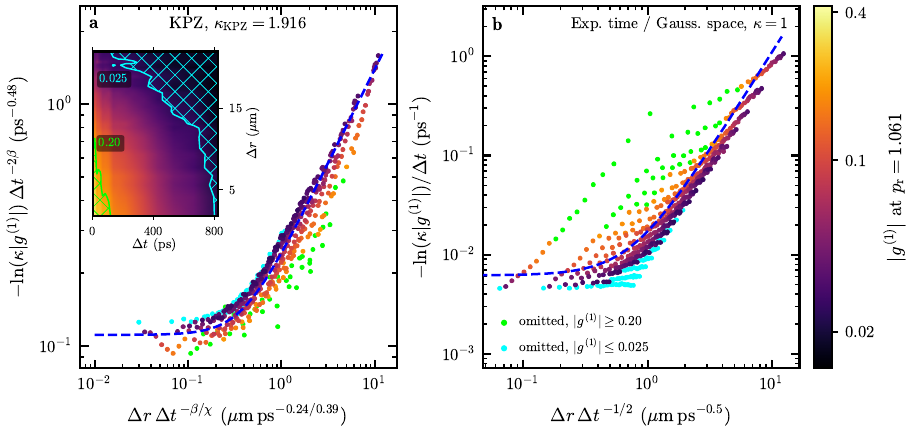}
\caption{\textbf{Low-power scaling collapses.}
\textbf{a}, KPZ coordinates with the joint cut-fit normalization $\kappa_\mathrm{KPZ}=1.916$, with the raw $|g^{(1)}|$ map and the thresholds $|g^{(1)}_\mathrm{min}|=0.025$ and $|g^{(1)}_\mathrm{max}|=0.20$ in the inset.
\textbf{b}, EG coordinates without normalization ($\kappa=1$).
Colours, markers and scaling-function fits as in Fig.\,\ref{fig:reply_low_power_collapses}.}
\label{fig:reply_collapses_appendix}
\end{figure}

To assess how normalization affects the collapses, Figs.\,\ref{fig:reply_low_power_collapses} and \ref{fig:reply_collapses_appendix} show both models with and without the provisionally allowed correction.

\FloatBarrier

\section{Fit of the experimental KPZ scaling function}
\label{sec:reply_experimental_fit}
For the $\kappa=1$ KPZ scaling collapse at $p_\mathrm r=1.061$ (Fig.\,\ref{fig:reply_low_power_collapses}\textbf{a}), we minimize squared distances perpendicular to the scaling curve in logarithmic coordinates, weighted by map area and measurement uncertainty.
Area weighting accounts for nonuniform sampling and prevents densely sampled short delays from dominating the fit.
The Michelson interferometer delay stage spacing defining the $\Delta t$-axis is a measurement choice.
We retain all measured points, without the hypothesis-test-based exclusion used in our original analysis~\cite{widmann_observation_2026}.
The collapse coordinates are undefined at $\Delta t=0$.

\section{Fit of the synthetic map}
\label{sec:reply_weights}
For the synthetic KPZ map in Fig.\,\ref{fig:reply_synthetic_kpz_to_st}\textbf{c}, we fit $\ln[(a_t+a_rX^2)/2]$ to $\ln Y$ using unweighted least squares.
We include all points with $0.025<|g^{(1)}|<0.20$ and $\Delta t>0$, each with equal weight.
The normalization is fixed at the experimental joint cut-fit value $\kappa_\mathrm{EG}=3.364$.
The fit gives $a_t=0.00628896\,\mathrm{ps}^{-1}$ and $a_r=0.01090516\,\mathrm{\mu m}^{-2}$.
As the data is synthetic, we do not give uncertainties for these parameters.

\section{Reconstruction of the comment's selected collapse}
\label{sec:reply_comment_reconstruction}
\begin{figure}[htbp]
\centering
\includegraphics[width=\textwidth]{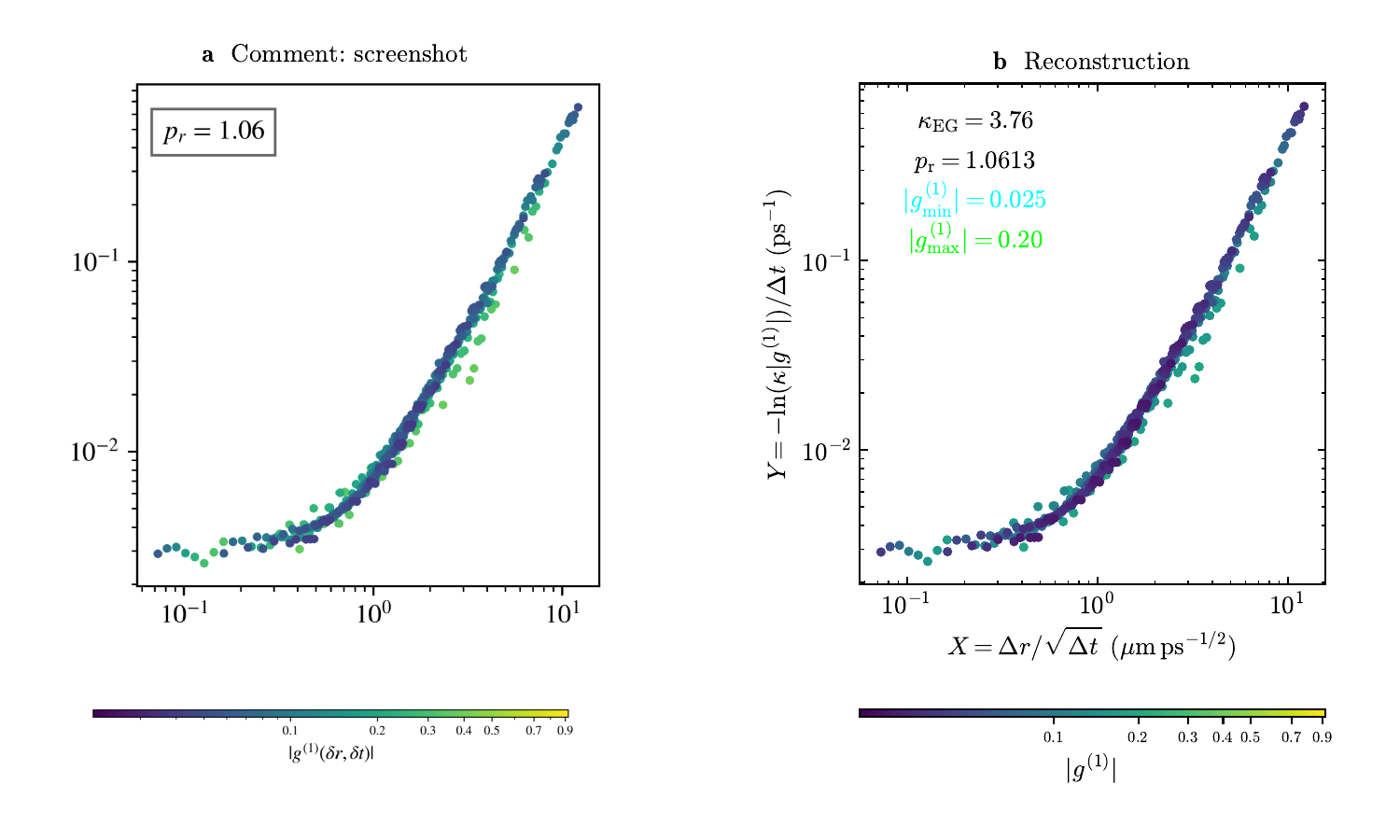}
\caption{\textbf{Reconstruction of the comment's low-power scaling collapse.}
\textbf{a}, Screenshot of the panel labelled $p_\mathrm{r}=1.06$ in Fig.~4 of Bloch et al.~\cite{Bloch2026CommentKPZ2D}, with its color bar placed below.
The source figure is cropped and rearranged here under the comment's CC BY 4.0 licence.
\textbf{b}, Reconstruction at $p_\mathrm{r}=1.0613$ using $0.025<|g^{(1)}|<0.20$, $\Delta t>0$ and $\kappa_\mathrm{EG}=3.76$.
}
\label{fig:reply_comment_reconstruction}
\end{figure}

Figure~\ref{fig:reply_comment_reconstruction} compares the comment's $p_\mathrm{r}=1.06$ EG square-lattice collapse with our reconstruction from the released data.
Applying similar color bar limits does not reproduce the marker colours in the comment's panel.

\section{Notes on the free-exponent fits of our original work}
\label{sec:reply_original_fits}
For the free-exponent fits in Figs.\,3C and D of our original work~\cite{widmann_observation_2026}, we used \texttt{scipy.optimize.minimize} (L-BFGS-B).
At $p_\mathrm{r}=1.104$ for the square lattice and $p_\mathrm{r}=1.079$ for the triangular lattice, the optimizer stopped at the initial KPZ exponents $\beta=0.24$ and $\chi=0.39$.
In our original work, we therefore plot the fit starting values.
We noticed this upon revision.
However, our observation of KPZ scaling rests on the fixed-exponent collapse of the full coherence map (Fig.\,\ref{fig:reply_low_power_collapses}\textbf{a}) at low excitation power, which does not use the free-exponent fit.

\end{appendices}

\bmhead{Use of generative AI}
During the preparation of this manuscript, the authors used large language models (Claude, Anthropic, and Codex, OpenAI) for language editing, for drafting individual passages and for cross-checks of the analysis.
The authors reviewed and verified all content and take full responsibility for it.

\bibliography{Text_bib}
\end{document}